\documentclass[preprintnumbers,amsmath,amssymbm,prd]{revtex4}
\usepackage{epsfig}
\usepackage{graphicx}

\begin{document}
\title{On the thermodynamic third law in dynamical formation of extremal Schwarzschild-de Sitter black holes}
\author{Shahar Hod}
\address{The Ruppin Academic Center, Emeq Hefer 40250, Israel}
\date{\today}

\begin{abstract}
A recent construction [arXiv:2611.34542] demonstrates the dynamical formation of the extremal Schwarzschild-de Sitter spacetime in finite time from regular initial data with a positive cosmological constant $\Lambda>0$ and uncharged matter, interpreting the result as a counterexample to the third law of black-hole thermodynamics. In the present compact paper we point out that while the construction establishes the finite-time formation of a degenerate Killing horizon in the geometric 
sense, it does not drive the system to physical absolute zero temperature ($T=0$). 
As shown by Bousso and Hawking [Phys. Rev. D {\bf 54}, 6312 (1996)], the extremal Schwarzschild-de Sitter spacetime lacks an asymptotically flat boundary for canonical Killing normalization and possesses a finite temperature scale $T=\sqrt{\Lambda}/(2\pi)>0$ associated with its static geodesic normalization, near-horizon Nariai ($\text{dS}_2\times S^2$) geometry, and regular Euclidean $S^2\times S^2$ instanton. Consequently, the dynamical formation of an extremal Schwarzschild-de Sitter horizon does not violate the physical (Nernst) 
third law of thermodynamics.
\end{abstract}
\maketitle

\section{Introduction}

The third law of black-hole thermodynamics is traditionally formulated in two closely related ways: (i) a physical (Nernst) statement that no physical process can reduce the temperature of a thermodynamic system to absolute zero ($T\to0$) in a finite number of steps or in finite time, and (ii) a geometric statement in general relativity that a non-degenerate horizon with surface gravity $\kappa>0$ cannot be driven to a degenerate horizon with $\kappa=0$ in finite advanced time under standard energy conditions \cite{Bar,Chan,Shap}.

In asymptotically flat black-hole spacetimes, such as Reissner-Nordstr\"om or Kerr, the timelike Killing generator $\xi=\partial_t$ is uniquely normalized at spatial infinity ($r\to\infty$), where the metric approaches the Minkowski line element. In this setting (we use natural Planck units in which $G=c=\hbar=k_{\text{B}}=1$), the surface gravity $\kappa$ of an event horizon is unambiguously tied to the Hawking temperature via \cite{Bar,Chan,Shap}
\begin{equation}\label{Eq1}
T_{\text{H}}={{\kappa}\over{2\pi}}\  ,
\end{equation}
so that the degenerate limit $\kappa\to0$ coincides directly with $T_{\text{H}}\to0$.

Recently, Tapia del Moral \cite{Tapia2026} constructed mathematically impressive spherically symmetric dynamical solutions via characteristic gluing in the presence of a positive cosmological constant $\Lambda>0$ that evolve from regular initial data of uncharged matter to an extremal Schwarzschild-de Sitter black hole in finite time. Those solutions are interpreted as counterexamples to the third law of black-hole thermodynamics without electric charge. In the present compact paper, we examine whether reaching the extremal Schwarzschild-de Sitter limit in finite time constitutes a violation of the physical third law of thermodynamics.

\section{Extremal Schwarzschild-de Sitter and the Bousso-Hawking temperature}

Consider the static spherically symmetric Schwarzschild-de Sitter spacetime characterized by 
the curved line element \cite{BoussoHawking1996}
\begin{equation}\label{Eq2}
ds^2=-f(r)dt^2+{1\over{f(r)}}dr^2+r^2(d\theta^2+\sin^2\theta d\phi^2)\ 
\end{equation}
with the lapse function
\begin{equation}\label{Eq3}
f(r)=1-{{2M}\over{r}}-{{\Lambda r^2}\over{3}}\  ,
\end{equation}
where $M>0$ is the mass parameter and $\Lambda>0$ is the cosmological constant. For $0<9M^2\Lambda<1$, the metric function $f(r)$ admits two positive roots corresponding to the black-hole event horizon $r_{\text{b}}$ and the cosmological horizon $r_{\text{c}}$, with $r_{\text{b}}<r_{\text{c}}$.

In the extremal (degenerate) limit,
\begin{equation}\label{Eq4}
9M^2\Lambda=1\ \ \ \ \Longleftrightarrow\ \ \ \ r_{\text{b}}=r_{\text{c}}\equiv r_{\text{d}}={{1}\over{\sqrt{\Lambda}}}\ \ \ \ ; \ \ \ \ M={{1}\over{3\sqrt{\Lambda}}}\  ,
\end{equation}
the two horizons coalesce into a double root of $f(r)$,
\begin{equation}\label{Eq5}
f(r)=-{{\Lambda}\over{3r}}(r-r_{\text{d}})^2(r+2r_{\text{d}})\  ,
\end{equation}
so that $f(r_{\text{d}})=f'(r_{\text{d}})=0$ and $f(r)\le0$ on both sides of $r_{\text{d}}$. In particular, the static region $r_{\text{b}}<r<r_{\text{c}}$ pinches off and disappears in the unrescaled coordinates (\ref{Eq2}).

Crucially, unlike asymptotically flat spacetimes, the Schwarzschild-de Sitter spacetime has no asymptotically flat region where a Killing vector can be canonically normalized to unit norm at infinity. Evaluating $\frac{1}{2}|f'(r_{\text{d}})|$ in the unrescaled coordinate $t$ yields zero merely as an artifact of coordinate breakdown, because the static patch collapses as $r_{\text{b}}\to r_{\text{c}}$.

As demonstrated in detail by Bousso and Hawking \cite{BoussoHawking1996} (see, in particular, the Appendix of Ref. \cite{BoussoHawking1996}), the physical surface gravities $\kappa_{\text{b,c}}$ of the black-hole and cosmological horizons require normalizing the timelike Killing vector $K=\gamma_t\partial_t$ to unit length ($K^2=-1$) on the unique static geodesic worldline at radius $r=r_{\text{g}}$, defined by 
\begin{equation}\label{Eq6}
f'(r_{\text{g}})=0\  ,
\end{equation}
where the gravitational attraction of the black hole balances the cosmological expansion exactly:
\begin{equation}\label{Eq7}
r_{\text{g}}=\left({{3M}\over{\Lambda}}\right)^{1/3}\ \ \ \ ; \ \ \ \ \gamma_t=f(r_{\text{g}})^{-1/2}=\left[1-(9\Lambda M^2)^{1/3}\right]^{-1/2}\  .
\end{equation}
In the sub-extremal regime ($0<9M^2\Lambda<1$), this static geodesic radius lies strictly within the static region between the two horizons, $r_{\text{b}}<r_{\text{g}}<r_{\text{c}}$, and approaches $r_{\text{d}}=1/\sqrt{\Lambda}$ from between them as the static patch pinches off in the extremal limit. An observer stationed at $r_{\text{g}}$ requires zero proper acceleration, providing the exact physical analog of an observer at spatial infinity in the asymptotically flat Schwarzschild limit ($\Lambda\to0$, where $r_{\text{g}}\to\infty$ and $\gamma_t\to1$). 

With this physical normalization ($K^2=-1$ at $r=r_{\text{g}}$), the surface gravities are given by \cite{BoussoHawking1996}
\begin{equation}\label{Eq8}
\kappa_{\text{b,c}}={{1}\over{2\sqrt{f(r_{\text{g}})}}}\left|f'(r_{\text{b,c}})\right|\  .
\end{equation}
Notice that as the extremal limit $9M^2\Lambda\to1$ is approached, both the numerator $|f'(r_{\text{b,c}})|$ and the normalization denominator $\sqrt{f(r_{\text{g}})}$ vanish at the same rate. Parameterizing a near-degenerate Schwarzschild-de Sitter spacetime by $9M^2\Lambda=1-3\epsilon^2$ with $0\le\epsilon\ll1$, Bousso and Hawking explicitly showed that the physical surface gravities (with $K^2=-1$ at $r=r_{\text{g}}$) expand as \cite{BoussoHawking1996}
\begin{equation}\label{Eq9}
\kappa_{\text{c,b}}=\sqrt{\Lambda}\left(1\mp{{2}\over{3}}\epsilon+{{11}\over{18}}\epsilon^2\right)+O(\epsilon^3)\  ,
\end{equation}
which smoothly approach the strictly positive value 
\begin{equation}\label{Eq10}
\lim_{\epsilon\to0}\kappa_{\text{c,b}}=\sqrt{\Lambda}>0\
\end{equation}
in the degenerate limit.

Accordingly, the thermal physics of the extremal Schwarzschild-de Sitter limit is governed by the cosmological scale rather than $T=0$:

(1) {\it Static geodesic normalization and near-horizon Nariai ($\text{dS}_2\times S^2$) geometry:} Rescaling near $r_{\text{g}}=1/\sqrt{\Lambda}$ via $r=r_{\text{g}}+\epsilon\rho$ and $t=\tau/\epsilon$ (with $\epsilon\to0$) yields the Nariai metric $\text{dS}_2\times S^2$ \cite{BoussoHawking1996},
\begin{equation}\label{Eq11}
ds^2_{\text{Nariai}}=-(1-\Lambda\rho^2)d\tau^2+{1\over{1-\Lambda\rho^2}}d\rho^2+{1\over{\Lambda}}(d\theta^2+\sin^2\theta d\phi^2)\  ,
\end{equation}
whose horizons at $\rho=\pm1/\sqrt{\Lambda}$ possess surface gravity 
\begin{equation}\label{Eq12}
\kappa_{\text{N}}=\sqrt{\Lambda}>0\
\end{equation}
with respect to the proper time $\tau$ of the static geodesic observer at $\rho=0$ [the radius $r_{\text{g}}$ where $f'(r)=0$], in exact agreement with the $\epsilon\to0$ limit of Eq. (\ref{Eq10}).

(2) {\it Euclidean regularity ($S^2\times S^2$ instanton):} As further established in the Appendix of Ref. \cite{BoussoHawking1996}, for sub-extremal masses $0<9M^2\Lambda<1$, the distinct surface gravities $\kappa_{\text{b}}\neq\kappa_{\text{c}}$ correspond to distinct Euclidean identification periods $\psi_{\text{c,b}}^{\text{id}}=2\pi\left(1\pm\frac{2}{3}\epsilon-\frac{1}{6}\epsilon^2\right)+O(\epsilon^3)$, preventing simultaneous removal of conical singularities at both horizons. At the degenerate limit $\epsilon=0$ ($9M^2\Lambda=1$), the two periods coincide at $\psi^{\text{id}}=2\pi$ and the Euclidean section closes off smoothly as a regular $S^2\times S^2$ instanton of radius $1/\sqrt{\Lambda}$ with a fixed thermal periodicity determined by $\Lambda$ \cite{BoussoHawking1996}.

Both the physical geodesic observer normalization (\ref{Eq10})-(\ref{Eq11}) and the Euclidean instanton regularity yield a strictly positive temperature determined by the cosmological constant \cite{BoussoHawking1996}:
\begin{equation}\label{Eq13}
T_{\text{BH}}={{\sqrt{\Lambda}}\over{2\pi}}>0\  .
\end{equation}

\section{Geometric versus thermodynamic third law}

The distinction between the geometric properties of the global extremal Schwarzschild-de Sitter spacetime (\ref{Eq5}) and its near-horizon Nariai limit (\ref{Eq11}) is important and must be stated clearly. The global extremal Schwarzschild-de Sitter solution is not identical to $\text{dS}_2\times S^2$: the former retains a non-constant areal radius $r$ and a central singularity at $r=0$, whereas the latter has constant $S^2$ radius $\Lambda^{-1/2}$ and two distinct horizons in the $(\tau,\rho)$ chart.

Accordingly, the result of Ref. \cite{Tapia2026} establishes that spherically symmetric neutral matter with $\Lambda>0$ can evolve from regular initial data to form a degenerate Killing horizon [$f'(r_{\text{d}})=0$ with respect to the unrescaled Killing generator extending smoothly across the horizon] in finite time. This addresses the {\it geometric} formulation of the third law in the presence of a positive cosmological constant.

However, from a {\it thermodynamic} standpoint, identifying the vanishing of the unrescaled coordinate derivative $f'(r_{\text{d}})=0$ with reaching physical absolute zero ($T=0$) is unwarranted when no asymptotically flat region fixes the Killing normalization and when the physical surface gravity (\ref{Eq8})-(\ref{Eq9}) and thermal scale (\ref{Eq13}) of the degenerate/Nariai limit are strictly positive, $T_{\text{BH}}=\sqrt{\Lambda}/(2\pi)>0$ \cite{BoussoHawking1996}. Because the resulting state is not at zero temperature, dynamically forming an extremal Schwarzschild-de Sitter horizon in finite time does not cool a system to $T=0$ and therefore does not violate the physical third law of thermodynamics.

\section{Summary}

While dynamical collapse with $\Lambda>0$ can produce an extremal Schwarzschild-de Sitter horizon in finite time in the geometric sense of a degenerate Killing horizon \cite{Tapia2026}, Bousso and Hawking's analysis \cite{BoussoHawking1996} shows that proper normalization of the timelike Killing vector on the static geodesic orbit $r_{\text{g}}=(3M/\Lambda)^{1/3}$ yields a non-vanishing surface gravity $\kappa\to\sqrt{\Lambda}$ and temperature $T_{\text{BH}}=\sqrt{\Lambda}/(2\pi)>0$ rather than physical absolute zero. Thus, no violation of the thermodynamic third law occurs.


\bigskip
\noindent
{\bf ACKNOWLEDGMENTS}
\bigskip

This research is supported by the Carmel Science Foundation. I would
like to thank Yael Oren, Arbel M. Ongo, Ayelet B. Lata, and Alona B.
Tea for helpful discussions.


\end{document}